\documentclass[prd,superscriptaddress,nofootinbib,preprint]{revtex4-2}
\usepackage{graphicx}
\usepackage[usenames,dvipsnames]{color}
\usepackage{amsmath}
\allowdisplaybreaks
\newenvironment{bsmallmatrix} 
{\left[\begin{smallmatrix}} 
	{\end{smallmatrix}\right]}
\newcommand{\nn}{\nonumber}
\usepackage{float}
\usepackage[colorlinks]{hyperref}
\usepackage{etoolbox} % Usually already installed in MiKTeX

\BeforeBeginEnvironment{eqnarray}{\vspace{-6pt}}
\AfterEndEnvironment{eqnarray}{\vspace{-6pt}}

﻿

﻿

\newcommand{\be}{\begin{eqnarray}}                                             
\newcommand{\ee}{\end{eqnarray}}

\begin{document}
        \title{Hamiltonian Formulation and Constraint studies in Non-Perturbative QCD}
	\author{Tejas}
	\email{256902@juitsolan.in} 
	\affiliation{Department of Physics \& Materials Science,Jaypee University of Information Technology, Waknaghat, Solan, India}
		\author{Haresh  Raval}
	\email{haresha.raval@juitsolan.in} 
	\affiliation{Department of Physics \& Materials Science,Jaypee University of Information Technology, Waknaghat, Solan, India}
	 \author{Bhabani Prasad Mandal}
	\email{bhabani.mandal@gmail.com,} 
	\affiliation{Department of Physics, Banaras Hindu University, Varanasi,India}

		\begin{abstract}
	      The knowledge of constraints and dynamical quantities in a field theory is imperative as it gives insight into whereabouts of the dynamics of the theory. Dirac-Bergman algorithm has not been properly implemented within field theoretic framework. In this paper, we lay down the Hamiltonian formalism and study constraints of  Quantum Chromodynamics (QCD) model gauge fixed with a particular quadratic gauge, which is found to have notable non-Perturbative implications. We find that there exist three primary and one secondary constraints but no tertiary constraints in this theory. To be able to quantize the theory and exhibit consistency of Dirac-Bergman algorithm in this gauge theory, we also develop constraint matrix and derive Dirac Brackets between different dynamical variables of the system.		
	        \end{abstract}
		\maketitle
		\pagebreak
	         \section{Introduction}
	         
	         The Hamiltonian formulation of a field theory provides a systematic framework for identifying its dynamical degrees of freedom, uncovering its constraint structure, and constructing a consistent canonical quantization. In theories possessing gauge symmetries, the transition from the Lagrangian to the Hamiltonian description is generally nontrivial because the Lagrangian is singular, in the sense that the matrix of second derivatives of the Lagrangian density with respect to the field velocities is not invertible. Consequently, the canonical momenta cannot, in general, be expressed uniquely in terms of the field velocities. This leads to constraints among the canonical variables, which must be treated consistently to establish the physical phase space and the appropriate algebra of observables. The systematic analysis of such systems was developed through the Hamiltonian methods of Dirac and Bergmann and forms the basis of the modern theory of constrained dynamical systems \cite{Dirac:1958sq,Bergmann:1949aa,Henneaux:1994lbw,sundermeyer1982constrained}.

The Dirac--Bergmann algorithm provides a systematic procedure for identifying and classifying constraints in singular Lagrangian systems. The analysis begins by defining the canonical momenta and identifying the primary constraints that arise from the degeneracy of the Legendre transformation. The canonical Hamiltonian is then constructed, and the primary constraints are incorporated into the total Hamiltonian with undetermined Lagrange multipliers. Requiring the constraints to remain preserved under Hamiltonian evolution generates consistency conditions, which may yield secondary or higher-order constraints and may also determine some of the multipliers. The procedure terminates when no new independent constraints arise and the constraint surface is preserved under time evolution. The resulting constraint algebra distinguishes first-class constraints, which are associated with gauge freedom under the appropriate regularity conditions, from second-class constraints, which restrict the allowed phase-space configurations. This distinction is essential for determining the number of independent physical degrees of freedom and for formulating a consistent quantization scheme  \cite{Dirac:1958sq,dirac1964lectures,Henneaux:1994lbw,sundermeyer1982constrained}.

An important consequence of the presence of second-class constraints is that the canonical Poisson brackets are no longer the appropriate brackets for dynamics restricted to the constraint surface. Dirac introduced a modified bracket, now known as the Dirac bracket, which incorporates the second-class constraints directly into the phase-space algebra \cite{dirac1964lectures,Henneaux:1994lbw}. For a set of independent second-class constraints $\chi_a$, with constraint matrix
\begin{equation}
 C_{ab}(\mathbf{x},\mathbf{y})
 = \{\chi_a(\mathbf{x}),\chi_b(\mathbf{y})\},
\end{equation}
the Dirac bracket of two phase-space functionals $F$ and $G$ is defined as
\begin{align}
 \{F,G\}_{D} ={}& \{F,G\} \nonumber\\
 &-\int d^3u\,d^3v\,
 \{F,\chi_a(\mathbf{u})\}
 C^{-1}_{ab}(\mathbf{u},\mathbf{v})
 \{\chi_b(\mathbf{v}),G\},
 \label{eq:dirac-bracket}
\end{align}
where $C^{-1}_{ab}$ denotes the inverse of the constraint matrix, understood as an integral kernel. The Dirac bracket is constructed so that the second-class constraints can be imposed strongly, that is, as exact equalities within the reduced phase-space description. It therefore provides a natural starting point for canonical quantization when second-class constraints are present \cite{dirac1964lectures,Henneaux:1994lbw}.

Quantum chromodynamics (QCD), the non-Abelian gauge theory of quarks and gluons, provides a particularly important setting for the Hamiltonian analysis of constrained field systems. The gauge fields possess nontrivial self-interactions, and the canonical momenta associated with their temporal components are constrained. In the conventional Yang--Mills formulation, these features lead to primary constraints and, through their preservation in time, to the non-Abelian Gauss-law constraints. Gauge fixing modifies the constraint structure and can change the classification of constraints, depending on the gauge condition and the formulation adopted. A systematic Hamiltonian analysis must therefore account for the gauge-fixing condition, its consistency under time evolution, and the resulting algebra of constraints before the physical phase space and canonical brackets can be specified \cite{Henneaux:1994lbw,sundermeyer1982constrained}. Further studies on the algorithm are done in \cite{Anderson:1951ta,Bergmann1949NonLinearFT,Bergmann:1955aa} and more recent studies in \cite{Scardicchio:2002aa,Brown:2022aa,Caires:2022aa,Brown:2022iez,Gomez:2024awn,Zhou:2025obm,Russkov:2026aa}

Although the Hamiltonian structure of Yang--Mills theories is well established, the explicit implementation of the Dirac--Bergmann procedure remains important for gauge choices in which the gauge-fixing term modifies the canonical structure in a nontrivial manner. In particular, a quadratic gauge condition can affect the relations between canonical momenta and field velocities and thereby influence the number, form, and classification of the constraints. The resulting constraint matrix and its inverse provide a direct test of the internal consistency of the Hamiltonian formulation and determine the Dirac brackets among the dynamical variables. These questions are relevant to canonical treatments of gauge-fixed QCD, particularly when the gauge choice is intended to facilitate the investigation of non-perturbative properties.

In this paper, we investigate the Hamiltonian formulation and constraint structure of QCD in a specified quadratic gauge by implementing the Dirac--Bergmann algorithm explicitly. Starting from the gauge-fixed Lagrangian density, we derive the canonical momenta and construct the corresponding Hamiltonian. We identify three primary constraints and obtain one secondary constraint from their preservation under time evolution. We then examine the consistency conditions to establish whether further independent constraints arise. Having determined the complete constraint set, we construct the constraint matrix and calculate its inverse wherever it exists, thereby obtaining the Dirac brackets between the relevant dynamical variables. This analysis provides a systematic basis for assessing the consistency of the constrained Hamiltonian description and for formulating the subsequent canonical quantization of the gauge-fixed theory.
   
	         Particular theory of interest of Quantum Chromodynamics (QCD) in this paper relies on the quadratic gauge fixing which was first introduced in\cite{Raval:2015aa}as,
	          \begin{equation}
	          \label{eq:gauge condition}
	          H^a\left[G^{\mu}(x)\right]=G_{\mu}^a(x)G^{{\mu}a}(x)=f^a(x)	        
	          \end{equation}
	          where $f^a(x)$ is an arbitrary function of x. The Lagrangian for the theory is given as below,	           
	             \begin{eqnarray}
	              \label{eq:LQCD}
	          \mathcal{L}_{QCD}=-\frac{1}{4}F_{\mu\nu}^aF^{{\mu\nu}a}-\frac{1}{2\zeta}\left(G_{\mu}^aG^{{\mu}
	          a}\right)^2-2\bar{c}^aG_{\mu}^a\left(\mathcal{D}^{\mu}c\right)^a.
	             \end{eqnarray}
	      	 where, $c$ and $\overline{c}$ are ghosts and anti ghosts, $G_{{\mu}{\nu}}^a$ are gluon fields. $F_{{\mu}{\nu}}^a=\partial_{\mu}G_{\nu}^a-\partial_{\nu}G_{\mu}^a-gf^{abc}G_{\mu}^bG_{\nu}^c$ is the field strength tensor and $(\mathcal{D}_{\mu}c)^a=\partial_{\mu}c^a-gf^{abc}G_{\mu}^bc^c$ is covariant derivative repeated indices $a,b,c$ are summed over 1 to $N^2-1$. The expansion of the term $\frac{1}{2\zeta}\left(G_{\mu}^aG^{{\mu}
	      	 	a}\right)^2$ goes as $\frac{1}{2\zeta}\left(G_{\mu}^1G^{{\mu}
	      	 	1}\right)^2+\frac{1}{2\zeta}\left(G_{\mu}^2G^{{\mu}
	      	 	2}\right)^2+\frac{1}{2\zeta}\left(G_{\mu}^3G^{{\mu}
	      	 	3}\right)^2+...$.
                    
                 QCD with the above quadratic gauge has been studied in various contexts.This quadratic gauge fixed theory is found to have substantial implications in infra-red sector QCD namely signatures of confinement \cite{Raval:2021aa} and absence of Gribov ambiguity \cite{Raval:2016aa}. Some other useful findings related to this theory are discussed in references \cite{Raval:2016sxe,Raval:2020mre}. For example in Ref. \cite{Raval:2021atg}, it is shown that transition from deconfined phase to confined phase is PT breaking phase transition. 
                                                        		
		﻿\section {Hamiltonian Formulation and Constraints }		 
		 As the gauge fixing is algebraic in nature, the Hessian matrix of the theory,  $$H= \bigg(\frac{\partial^2\mathcal{L}_{QCD}}{\partial\dot{\Phi_i}\partial\dot{\Phi_j}}\bigg) \ \ \text{where $\Phi_i$ are fields,}$$ remains singular. This implies that the system has constraints. We begin the analysis of these constraints by first calculating the conjugate momenta of different phase space variables $G_i^a$, $G^{0a}$, $\bar{c}^a$, $c^a$ respectively as follows,	        	         	          	          
	           \begin{subequations}\label{eq:CM}
	           \begin{eqnarray}
	           \pi^{ia}&=&\frac{\partial \mathcal{L}_{QCD}}{\partial\dot{G_i^{a}}}=F_{0i}^{a} \label{eq:sub2}\\
	           \pi^{0a}&=&\frac{\partial \mathcal{L}_{QCD}}{\partial\dot{G^{0a}}}=0 \label{eq:sub1}\\	           	            	          	          
	            p_{\bar{c}}&=&\frac{\partial \mathcal{L}_{QCD}}{\bar{\partial\dot{c}}}=0 \label{eq:sub3}\\
	            p_c&=&\frac{\partial \mathcal{L}_{QCD}}{\partial\dot{c}}=2\bar{c}^aG^{0a}\label{eq:sub4} 	     
		  \end{eqnarray}
		  \end{subequations}
	       From the equations above, we see that there are three primary constraints in the system which are given in the Eqs. \eqref{eq:sub1},\eqref{eq:sub3},\eqref{eq:sub4}. We represent these constraints by $\theta_i$, $i=1,2,3$ and list them out ex as below,	          
	          \begin{eqnarray}
	          \label{eq:pri con}	          
	          \nn \theta_1(x)&=&\pi^{0a}(x)\approx0\\
	           \nn \theta_2(x)&=&p_c^a(x)-2\bar{c}^a(x)G^{0a}(x)\approx0\\
                    \theta_3(x)&=&p_{\bar{c}}^a(x)\approx0 ,                             
                    \end{eqnarray}                    
                  where group index $a$ is a free index.
                  Weak equality ($\approx$) shows that these constraints hold true on the constraint surface only.
                  Now, Canonical Hamiltonian corresponding to the Lagrangian in Eq.~\eqref{eq:LQCD} is defined by Legendre's transform as follows,                   
                   \begin{eqnarray} 
                   \label{eq:Hc}
                   H_c=\Pi^{0a}\dot{G}^{0a}+\Pi_i^a\dot{G}_i^a+\dot{c}^a p_c^a+\dot{\bar{c}}^ap_{\bar{c}}^a-\mathcal{L}_{QCD}
                   \end{eqnarray}
                  Upon substituting conjugate momenta from Eq. \eqref{eq:CM}  in Eq.~\eqref{eq:Hc} we get the following expression for Canonical Hamiltonian,                  
                   \begin{eqnarray}
                    H_c&=&\int{d^3x}\bigg(\frac{1}{2}\Pi^{ie}\Pi_i^e+\frac{1}{4}F_{ij}^eF^{eij}+\frac{1}{2\zeta}\left(G_{\mu}
                   ^eG^{e{\mu}}\right)^2\\\nn
                    \\\nn &&-G^{0e}\left(\mathcal{D}_i\Pi_i\right)^e+2gf^{efg}\bar{c}^eG_0^eG_0^fc^g+2\bar{c}^eG^{ei}
                    \left(\mathcal{D}_ic\right)^e\bigg).\end{eqnarray}
                    where group indices $e,f,g$ are  summed over $1$ to $N^2-1$ as they are appearing the Hamiltonian. From Eq. \eqref{eq:sub1}, we see that the conjugate momenta of $G^{0a}$ vanishes. This suggests that $G^{0a}$  is not a dynamical variable in this theory,  but at the same time it is not a  simple Lagrange multiplier also contrary to the case of pure Yang-Mills as it appears in the gauge fixing term $\frac{1}{2\zeta}\left(G_{\mu}^aG^{a{\mu}}\right)^2$ and the interaction term $gf^{abc}\bar{c}^aG_0^aG_0^bc^c$ in addition to $G^{0a}\left(\mathcal{D}_i\Pi_i\right)^a$ term. We also note from Eq. \eqref{eq:LQCD} that ghosts have no kinetic term, secondly the conjugate momenta of anti-ghost fields vanish which implies that $\bar{c}$ like $G^{0a}$ is also not a dynamical variable rather just a Grassmann number, whereas ghosts continue to act as non propagating dynamical field owing to their non-zero conjugate momenta. The distinction in the nature of ghosts and anti-ghosts is due to the fact that they appear unevenly in the ghost terms. %This phenomenon that ghosts and anti ghosts act differently in the dynamics of quadratic gauge fixed theory is unusual and different than the dynamics of other gauge standard gauge fixed theories where ghost and anti-ghosts are either auxiliary fields or propagating fields.                                                     
                   As there are constraints present in the system, the canonical Hamiltonian obtained by the Legendre's transform is not the exact Hamiltonian of the system. Hence, we 
                   formulate the primary Hamiltonian which takes into account the constraints of the model as per the Dirac Bergman \cite{dirac1964lectures,Caires:2022aa,Brown:2022iez,Zhou:2025obm,Scardicchio:2002aa,Brown:2022aa}
                   Algorithm as follows,                                               
                   \begin{equation}\label{eq:primaryhamiltonian}
                   H_p=H_c+\int{d^3x}\bigg(v^e\pi_0^e+\bar{\omega}^ep_{\bar{c}}^e+
                  \omega^e\left(p_c^e-2\bar{c}
                  ^eG^{0e}\right)\bigg)\end{equation}
                   $v^e,\bar{\omega}^e,\omega^e$ are the Lagrange multipliers and the group index $e$ is summed over as it appears in the Hamiltonian. Poisson bracket (PB) of primary constraints with primary Hamiltonian in Eq. \eqref{eq:primaryhamiltonian} must vanish on the constraint surface as the constraints must hold for all times as long as the dynamics is talking place on the surface i.e.,
                  \begin{equation}\label{eq:pb1}
                \dot{\theta_i^a} (x) =\left\{\theta_i^a(x),H_p(y)\right\}\approx0.
                  \end{equation}
          Poisson Bracket(PB) in Eq. \eqref{eq:pb1} either gives us secondary constraints or determines the value of Lagrange multipliers, particularly the PB of $\pi^{0a}$ with the primary Hamiltonian  on the constraint surface,                                                           
               \begin{equation}
               \left\{\pi^{a}_0(x),H_p(y)\right\}\approx0
                \end{equation}                                            
                gives the following secondary constraint         
                \begin{equation}\label{eq:secondaryconstraint}
                \chi^a=\mathcal{D}_i\pi^{ia}(x)-\frac{2}{\zeta}(G^{{\mu}a}(x)G_{\mu}^a(x))G^{a}_0(x)+2gf^{abc}
                \bar{c}
                ^b(x)G^{0b}(x)c^c(x)+\frac{2\bar{c}^a(x)G_i^a(x)\mathcal{D}^ic^a(x)}{G^{0a}
                (x)}\approx0\\.               
                \end{equation}               
               where $a$ is a free index of the constraint and the rest indices are considered to be summed over. Please see Appendix I for derivation of $\chi^a$.
               The secondary constraint in Eq. \eqref{eq:secondaryconstraint} as we will see ahead is second class contrary to the case of pure Yang-Mills where the secondary constraint $\mathcal{D}^iE_i\approx0$ is first class. Generally, it is observed that the secondary constraint is the equation of motion (e.o.m) for one of the phase space variable of the theory, e.g secondary constraint $\mathcal{D}^iE_i\approx0$ in pure Yang-Mills is the equation of motion for the variable $G_0^a$, but the secondary constraint  in Eq. \eqref{eq:secondaryconstraint} does not represent the equation of motion for the same variable $G^{0a}$ in this theory for e.o.m  in the present theory is given as,
               \begin{equation}
            \mathcal{D}^{i}\pi^a_i-\frac{2}{\zeta}\left(G^{{\mu a}}G^a_{\mu}\right)G_{0}^a-2\left(\bar{c}^a(\mathcal{D}_{0}c)^a-gf^{dac}G_{0}^d\bar{c}^dc^c\right)=0.
               \end{equation}
                The change in the nature of secondary constraint from first class in pure Yang-Mills to second class in the Quadratic gauge fixed theory is a consequence of gauge fixing in present theory.
               PB of remaining constraints $p_c^a(x)-2\bar{c}^a(x)G_0^a(x)$, $p_{\bar{c}}^a(x)$ with the primary Hamiltonian on the constraint surface gives us  values of Lagrange multipliers  $\omega^a, \bar{\omega}^a$  respectively  as following,                                   
             \begin{eqnarray}\label{eq:ome}
             \nn\omega^a&=&-\bigg(\frac{G_i^a\mathcal{D}_ic^a}{G^{0a}}+gf^{abc}G^{0b}
               c^c\bigg)\\ 
             \nn\\\bar{\omega}^a&=&\frac{v^a\bar{c}^a+\mathcal{D}_i\left(\bar{c}^aA^{ia}\right)-gf^{abc}
             G^{0b}G^{0c}\bar{c}^b}{G^{0a}}.
               \end{eqnarray}             
             where $a$ is a free index.
             Primary Hamiltonian now becomes, 
              \begin{eqnarray}
              \nn H_p=&&H_c+\int{d^3x}\bigg(v^e\pi_0^e+\big(\frac{v^e\bar{c}^e+\mathcal{D}_i\left(\bar{c}^eA^{ie}\right)-gf^{efg}G^{0f}G^{0g}
               \bar{c}^f}{G^{0e}}\big)p_{\bar{c}}^e\\\nn
             \\\nn&&-\big(\frac{G_i^e\mathcal{D}_ic^e}
               {G^{0e}}+gf^{efg}G^{0f}c^g\big)\left(p_c^e-2\bar{c}^eG_0^e\right)\bigg).\\\nn
               \nn\\&&=v^e\bigg(\pi_0^e+\frac{p_{\bar{c}}\bar{c}^e}{G_0^e}\bigg)+Other \ terms                           
               \end{eqnarray}
             where repeated indices are summed over. 
             Checking whether the system has tertiary constraints or not, we need to find the PB of secondary constraint $\chi^a$ with primary Hamiltonian on the constraint surface which simplifies as following,                                            
            \begin{align}\label{eq:ve}
              \nn&\left\{\chi^a,H_p\right\}\approx0.\\                                                                                                       
              \nn&v^e\{\chi^a,\pi_0^{e}+\frac{p_{\bar{c}}^e\bar{c}^e}{G^{0e}}\}+\{\chi^a, other \ terms\}\approx 0\\                          
               \nn&v^e\lambda^{ae}+\mathcal{F}^a(G_{\mu}^a,c^a,\bar{c}^a)\approx0\\                         
               \nn&v^e\lambda^{ae}+\mathcal{F}^a(G_{\mu}^a,c^a,\bar{c}^a)\approx0\\
                &v^{e}\lambda^{ae}=-\mathcal{F}^a(G_{\mu}^a,c^a,\bar{c}^a).                
                \end{align}                  
                We have calculated $\lambda^{ae}$ along with the different PBs appearing in $\mathcal{F}^a(G_{\mu}^a,c^a,\bar{c}^a)$ in Appendix-II. As $\lambda^{ae}\ne0$, we see that  Eq.~\eqref{eq:ve} is a matrix equation which can be solved in principle for $v^e$ and the Dirac Bergman algorithm terminates here. Therefore, it can be inferred that the model contains no tertiary and further constraints. To ease the understanding of next sections, the constraints calculated in this section are represented by $\phi$ now and listed below,              
                \begin{align}
                \label{eq:constraints}
                \nn\phi_1&=\pi^{0a}(x)\approx0\\
                \nn\phi_2&=\mathcal{D}_i\pi^{ia}(x)-\frac{2}{\zeta}(G^{{\mu}a}(x)G_{\mu}^a(x))G^{a}_0(x)
                +2gf^{abc}\bar{c}^b(x)G^{0b}(x)c^c(x)\\
              &+\frac{2\bar{c}^a(x)G_i^a(x)\mathcal{D}^ic^a(x)}
                {G^{0a}(x)}\approx0  \\            
               \phi_3&=p_c^a(x)-2\bar{c}^a(x)G^{0a}(x)\approx0\nn\\
                \phi_4&=p_{\bar{c}}^a(x)\approx0.\nn
                \end{align}                                       
         \section{Constraint Matrix of the theory } 
                  The usual method of promoting the PB among fields and their conjugate momenta to corresponding commutator to quantize the theory fails here as  constraints listed above are second class as we will see in this section. Hence,  quantizing the theory properly necessitates brackets known as Dirac brackets which are consistent with these second class constraints in the system\cite{dirac1964lectures}. Dirac Brackets  are defined as follows,
                  \begin{eqnarray}\label{eq:DB}
\nn\left\{F^{r}(z_1),Q^{s}(z_2)\right\}_{DB}=&&\{F^{r}(z_1),Q^{s}(z_2)\}\\
\nn\\&&\nn-\int{d^3x}\int{d^3y}\sum_{ae}\sum_{LM}\{F^{r}(z_1),\phi^a_L(x)\}(\mathcal{M}^{-1})^{LM}\{\phi^e_M(y),Q^{s}(z_2)\},\\
\end{eqnarray}
here, $F$, $Q$ are any functions of dynamical variables  and $(\mathcal{M}^{-1})^{LM}$ is the inverse of the constraint matrix $\mathcal{M}$  made using second class constraints. To formulate this constraint matrix and its inverse, we now compute the Poisson brackets of the constraints in Eq. \eqref{eq:constraints} among themselves. The non trivial PBs are simplified below              
          \begin{subequations} \label{eq:conmatrix}  
          	\begin{eqnarray}      
1.\nn\left\{\phi_1^a(x),\phi_2^e(y)\right\}=&&\Bigg(\frac{2}{\zeta}\bigg(2G^{0a}(y)G^{0e}(y)-G^{{\nu}a}(y)G_{\nu}^a(y)(\delta^{ae})\bigg)\\\nn
           &&-2gf^{eag}\bar{c}^a(y)c^g(y)+\frac{2\bar{c}^e(y)G_i^e(y)\mathcal{D}^ic^e(y)\delta^{ae}}{(G^{0e})^2}\Bigg)\delta^3(x-y)\\
           =&&A_y^{ae}\delta^3(x-y)\\
           2.\nn\left\{\phi_1^a(x),\phi_3^e(y)\right\}=&&2\bar{c}^e(y)(\delta^{ae}\delta^3(x-y))\\
                =&&B_y^{ae}\delta^3(x-y)\\
                3.\left\{\phi_2^a(x),\phi_3^e(y)\nn \right\}=&&-\bigg(2gf^{abe}\bar{c}^b(x)G^{0b}(x)(\delta^3(x-y))+\frac{2\bar{c}^a(x)G_i^a(x)\mathcal{D}^{ix}(\delta^{ae}\delta^3(x-y))}{G^{0a}(x)}\bigg)\\
                =&&C_x^{ae}\delta^3(x-y)\label{eq:conmatrix2}\\
                4.\nn \left\{\phi_2^a(x),\phi_4^e(y)\right\}=&&-\bigg(2gf^{aec}G^{0e}(x)c^c(x)+\frac{2\delta^{ae}G_i^a(x)\mathcal{D}^{ix}c^a(x)}{G^{0a}(x)}\bigg)\delta^3(x-y)\\
                =&&D_x^{ae}\delta^3(x-y)\\
                5.\nn \left\{\phi_3^a(x),\phi_4^e(y)\right\}=&&2G_0^a(x)(\delta^{ae}\delta^3(x-y))\\
                =&&E_x^{ae}\delta^3(x-y),\label{eq:conmatrix1}
            \end{eqnarray}      
            \end{subequations}                    
              where group indices $a,e$ are free here as they both appear constraints   and rest of the repeated  indices are summed over, the indices $i,j$ are space indices. The variables $B$,$C$,$D$ are Grassmannian and $A,E$ are classical, further $C$ is also operator valued as it contains covariant derivative $\mathcal{D}$. The subscripts $x$ or $y$ along side the variables $A,B,C,D,E$ indicates that these variables are functions of $x$ or $y$  e.g., $A_y^{ae}$ implies that $ A $  is a function of $y$ with free indices $a$,$e$. We note that
              all  the constraints have non vanishing PB with at least one other constraint, which confirms that all of them are  second class constraints. Now,                                                                                                                                                                        
           by definition an element of Constraint matrix is given as follows,
            \begin{eqnarray}
             \mathcal{M}^{ae}_{LM}(x,y)=\{\phi_L^a(x),\phi_M^e(y)\}.
              \end{eqnarray}            
             Therefore,  using  Eq.~\eqref{eq:conmatrix}, the $4 \times 4$  constraint matrix $ \mathcal{M}^{ae}$   in our case becomes                                                    
              \begin{eqnarray}\label{eq:Cmatrix}
                                           \nn\mathcal{M}^{ae}(x,y)&=&\begin{bmatrix}
                                           0&\left\{\phi_1^a(x),\phi_2^e(y)\right\}&\left\{\phi_1^a(x),\phi_3^e(y)\right\}&0\\ 
                                          \left\{\phi_2^a(x),\phi_1^e(y)\right\}& 0&\left\{\phi_2^a(x),\phi_3^e(y) \right\}&\left\{\phi_2^a(x),\phi_4^e(y)\right\} \\
                                          \left\{\phi_3^a(x),\phi_1^e(y)\right\}&\left\{\phi_3^a(x),\phi_2^e(y) \right\}& 0&\left\{\phi_3^a(x),\phi_4^e(y)\right\} \\ 
                                           0&\left\{\phi_4^a(x),\phi_2^e(y)\right\}&\{\phi_4^a(x),\phi_3^e(y)\}&0\\
                                           \end{bmatrix} \\                                                                                                        
                           \nn\\\mathcal{M}^{ae}(x,y)&=&\begin{bmatrix}
                                           0&A_y^{ae}& B_y^{ae}&0\\ 
                                          -A_x^{ae}& 0& C_x^{ae}& D_x^{ae}\\
                                          -B_x^{ae}& -C_y^{ae}& 0& E_x^{ae}\\ 
                                           0&-D_y^{ae}&E_y^{ae}&0\\
                                           \end{bmatrix} \delta^3(x-y)                                                              
              \end{eqnarray}              
              Invertibilty of matrix $\mathcal{M}^{ae}(x,y)$ requires that  free indices $a=e$,  else variables $A,B,E$ blow up as they contain $\delta^{ae}$. Matrix inversion in the present case requires careful investigation as  variables B,C,D are  Grassmannian  and C is also operator valued therefore correct order of multiplication of these terms during the inversion process inevitably matters. For this reason the  usual method of inversion,  $A^{-1}= \frac{adj|A|}{det|A|}$ renders incompetent as it is oblivious to order of operations.
              To overcome this issue, we use method of Schur's complement \cite{Yagle_1985,Carlson_1986,Hackbusch,2005,Gallier2011} to invert the given Constraint matrix as  the order of multiplication of terms is fixed by process itself. Schur's complement starts by reducing the square matrix into $2 \times 2$ block diagonal form and then use `Schur's complement' of one of diagonal terms in the given matrix to compute the inverse. The constraint matrix in Eq. \eqref{eq:Cmatrix}  in $2 \times 2$ block diagonal form  can be written as follows,                            
\begin{equation}              
\mathcal{M}(x,y)=\begin{bmatrix}
                                        P&Q\\
                                        R&S
                             \end{bmatrix}\delta^3(x-y), 
\end{equation}
 where the elements P,Q,R,S are

\begin{eqnarray}
\nn P(x,y)&=&\begin{bmatrix}
0&A_y\\
A_x&0
\end{bmatrix}
\nn Q(x,y)=
\begin{bmatrix}
B_y & 0\\
C_x & D_x
\end{bmatrix}\\\nn\\
\\\nn R(x,y)&=&
\begin{bmatrix}
-B_x & -C_y\\
0 & -D_y
\end{bmatrix}
S(x,y)=
\begin{bmatrix}
0 & E_y\\
E_x & 0\\
\end{bmatrix}
\end{eqnarray}

Now, Schur's Complement of $S$ in $\mathcal{M}$ is
\begin{equation}\mathcal{T} = P - Q S^{-1} R\end{equation}
 where $S^{-1}(x,y)$ is given by
\begin{equation}
S^{-1}(x,y)=
\begin{bmatrix}
0 & E_y^{-1}\\
E_x^{-1} & 0
\end{bmatrix}
\end{equation}
From  Eq.~\eqref{eq:conmatrix1}, we infer that  invertibility of $S$ presumes that $G^{0a} \neq 0$.
In matrix form, $\mathcal{T}$ is expressed as follows
\begin{equation}
\mathcal{T}=
\begin{bmatrix}
0 & \Omega\\
\beta & \tau
\end{bmatrix},
\end{equation}
where elements $\Omega, \beta, \tau$ are expressed as given below
\be
\Omega = A_{y} + B_{y}E_{y}^{-1}D_{y}\nn\\
\beta = -A_{x} + D_{x}E_{x}^{-1}B_{x}\nn\\
\tau = D_{x}E_{x}^{-1}C_{y} + C_{x}E_{y}^{-1}D_{y}\nn
\ee
Calculating the complement inverse as,
\begin{equation}
\mathcal{T}^{-1}=
\begin{bmatrix}
-\beta^{-1}\tau\Omega^{-1} & \beta^{-1}\\
\Omega^{-1} & 0
\end{bmatrix},
\end{equation}
where
\be
&& \beta^{-1}=(-A_{x} + D_{x}E_{x}^{-1}B_{x})^{-1}=-A_x^{-1}\left(1+A_x^{-1}D_xE_x^{-1}B_x\right)\nn\\
&&\Omega^{-1}=(A_{y} + B_{y}E_{y}^{-1}D_{y})^{-1}=A_y^{-1}\left(1-A_y^{-1}B_yE_y^{-1}D_y\right)\nn
\ee
In the simplification above, we have used the fact that $B^2=D^2=0$  as they are Grassmann valued and therefore that $\sim \frac{1}{1+BD}=1-BD$.

Now, the inverse of Constraint matrix in Schur's complement  is given by,
\begin{equation}
\mathcal{M}^{-1}(x,y)=
\begin{bmatrix}
\mathcal{T}^{-1} & -\mathcal{T}^{-1}QS^{-1}\\
-S^{-1}R\mathcal{T}^{-1} & S^{-1}+S^{-1}R\mathcal{T}^{-1}QS^{-1}
\end{bmatrix}\delta^3(x-y).
\end{equation}\\
Substituting values of $\mathcal{T}^{-1}$, $S^{-1}$, $Q$ and $R$, the   $\mathcal{M}^{-1}$ (without $\delta^3(x-y)$ factor) above  becomes,
\begin{equation}\label{44m}
\begin{tiny}
\begin{bsmallmatrix}
\Phi&-A_x^{-1}(1+A_x^{-1}D_xE_x^{-1}B_x)&A_x^{-1}D_xE_x^{-1}&-\Phi B_yE_y^{-1}+A_x^{-1}(1+A_x^{-1}D_xE_x^{-1}B_x)C_xE_y^{-1}\\[10pt]
A_y^{-1}(1-A_y^{-1}B_yE_y^{-1}D_y)&0&0&-A_y^{-1}B_yE_y^{-1}\\[10pt]
E_y^{-1}D_yA_y^{-1}&0&0&E_y^{-1}-(E_y^{-1})^2D_yA_y^{-1}B_y\\[10pt]
E_x^{-1}B_x\Phi+E_x^{-1}C_y\left[A_y^{-1}\left(1-A_y^{-1}B_yE_y^{-1}D_y\right)\right]&-E_x^{-1}B_xA_x^{-1}&E_x^{-1}+(E_x^{-1})^{2}B_xA_x^{-1}D_x \ \thickspace&E_x^{-1}B_x{\Phi}B_yE_y^{-1}-E_x^{-1}B_xA_x^{-1}C_xE_y^{-1}+E_x^{-1}C_yA_y^{-1}B_yE_y^{-1}
\end{bsmallmatrix}
\end{tiny}
\end{equation}                                                          
here $\Phi=-\beta^{-1}\tau\Omega^{-1}$.  All terms $A,...,E$ and their respective inverses appearing in Eq.~\eqref{44m} are understood to have been  evaluated for $a=e$ e.g., $C$ in Eq.~\eqref{eq:conmatrix2} at  $a=e$  takes following simple form $$ C^{aa} (x)= \frac{2\bar{c}^a(x)G_i^a(x){\partial}^{ix}\delta^3(x-y)}{G^{0a}(x)},\ \ \text{$a$ is free index}.\\
$$

The calculated inverse can be checked to  satisfy usually expected condition for inverse, 

\begin{equation}
\int{d^3y}M(x,y)_{ik}M^{-1}(y,z)_{kj}=\delta^3(y-z)\delta_{ij} \ 
\end{equation}

 With constraint matrix  and its inverse in hand, we can move onto the final step of finding  the Dirac brackets between different phase space variables and exact Hamiltonian of the system.

\section{Dirac Brackets and Hamiltonian}
Using Dirac Bracket definition in Eq. \eqref{eq:DB}, we find  various Dirac brackets among phase space variables $G^{0a}, G^{ia},c^a,\bar{c^a}, \pi^{0a}, \pi^{ia}, p_c^a, p_{\bar{c}}^a$ in this section. Out of $36$, only $13$ Dirac brackets turn out to be non trivial. We have shown calculation of some tricky brackets in Appendix III. Here we list them down as given below
\begin{eqnarray*}
\nn1.)\left\{G^{0r}(z_1),G^{s}_l(z_2)\right\}_{DB} =&& A_{z_1}^{-1}\left(1+A_{z_1}^{-1}D_{z_1}E_{z_1}^{-1}B_{z_1}\right)\mathcal{D}_l^{z_1}\left(\delta^{rs}\delta^3(z_1-z_2)\right)\\\nn
\nn\\\nn2.)\ \left\{G^{0r}(z_1),c^s(z_2)\right\}_{DB}=&&\delta^{rs}A_{z_1}^{-1}D_{z_1}E_{z_1}^{-1}\delta^3({z_1}-{z_2})\\
\nn\\\nn3.)\ \ \  \left\{\bar{c}^{r}(z_1),c^s(z_2)\right\}_{DB}=&&-\delta^{rs}\left(E_{z_1}^{-1}(1+E_{z_1}^{-1}B_{z_1}A_{z_1}^{-1}D_{z_1})\right)\delta^3(z_1-z_2)\\
\nn\\\nn4.)\ \left\{G^{kr}(z_1),\bar{c}^s(z_2)\right\}_{DB}=&&-\mathcal{D}^{k}_{z_2}\left(\delta^{rs}\delta^3(z_1-z_2)\right)\left(A_{z_2}^{-1}B_{z_2}E_{z_2}^{-1}\right)\\
\nn\\\nn5.)\left\{G^{kr}(z_1),\pi_l^s(z_2)\right\}_{DB}=&&\delta^k_l\delta^{rs}\delta^3(z_2-z_1)\\
\nn\\\nn6.)\ \ \ \left\{c^r(z_1),p_c^s(z_2)\right\}_{DB}=&&-\delta^{rs}\delta^3(z_2-z_1)\\
\nn\\\nn7.)\left\{G^{0r}(z_1),G^{0s}(z_2)\right\}_{DB}=&&\delta^{rs}\bigg(A_{z_1}^{-1}D_{z_1}E_{z_1}^{-1}\left(\underline{C_{z_1}A_{z_1}^{-1}\delta^3(z_1-z_2)}+\underline{C_{z_2}\delta^3(z_1-z_2)}A_{z_2}^{-1}\right)\\
\nn\\\nn&&+A_{z_1}^{-1}\underline{C_{z_1}\delta^3(z_1-z_2)}A_{z_2}^{-1}D_{z_2}E_{z_2}^{-1}\bigg)\\
\nn\\\nn8.)\ \left\{G^{0r}(z_1),p_c^s(z_2)\right\}_{DB}=&&-\bigg(A_{z_1}^{-1}\left(1+A_{z_1}^{-1}D_{z_1}E_{z_1}^{-1}B_{z_1}\right)\bigg)\Bigg(2gf^{rbs}\bar{c}^b(z_2)G^{0b}(z_2)\\
\nn\\\nn&&-\delta^{rs}\mathcal{D}_{z_2}^i\frac{2\bar{c}^s(z_2)G_i^s(z_2)}{G^{0s}(z_2)}\Bigg)\delta^3(z_1-z_2)\\
\nn\\\nn9.)\ \left\{\pi^{kr}(z_1),\bar{c}^s(z_2)\right\}_{DB}=&&-\bigg(gf^{src}\pi^{kc}(z_1)+\delta^{rs}\frac{4}{\zeta}G^{kr}(z_1)G^{0s}(z_1)-\delta^{rs}\frac{2\bar{c}^{r}(z_1)}{G^{0r}(z_1)}\mathcal{D}^kc^r(z_1)\\
\nn\\\nn&&+\frac{2\bar{c}^{s}(z_1)}{G^{0s}(z_1)}gf^{src}c^c(z_1)G^{ks}(z_1)\bigg)\bigg(A_{z_2}^{-1}B_{z_2}E_{z_2}^{-1}\bigg)\delta^3(z_1-z_2)\\\nn
\nn\\\nn10.)\left\{G^{0r}(z_1),\pi^{s}_l(z_2)\right\}_{DB}=&&-A_{z_1}^{-1}\left(1+A_{z_1}^{-1}D_{z_1}E_{z_1}^{-1}B_{z_1}\right)\bigg(gf^{rsc}\pi^{kc}(z_2)+\delta^{rs}\frac{4}{\zeta}G^{ks}(z_2)G^{0s}(z_2)\\
\nn\\\nn&&-\delta^{rs}\frac{2\bar{c}^s(z_2)}{G^{0s}(z_2)}\mathcal{D}^kc^s+\frac{2\bar{c}^r(z_2)}{G^{0r}(z_2)}gf^{rsc}G^{kr}(z_2)c^c(z_2)\bigg)\delta^3(z_1-z_2)\\
\nn\\\nn11.)\ \ \ \left\{\bar{c}^{r}(z_1),\bar{c}^{s}(z_2)\right\}_{DB}=&&\delta^{rs}\bigg(E_{z_1}^{-1}B_{z_1}A_{z_1}^{-1}\underline{C_{z_1}\delta^3(z_1-z_2)}E_{z_2}^{-1}-E_{z_1}^{-1}\underline{C_{z_1}A_{z_1}^{-1}B_{z_1}E_{z_1}^{-1}\delta^3(z_1-z_2)}\\
\nn\\\nn&&-E_{z_1}^{-1}\underline{C_{z_2}\delta^3(z_1-z_2)}A_{z_2}^{-1}B_{z_2}E_{z_2}^{-1}\bigg)\\
\nn\\\nn12.)\ \left\{\bar{c}^{r}(z_1),p_c^{s}(z_2)\right\}_{DB}=&&E_{z_1}^{-1}B_{z_1}A_{z_1}^{-1}\bigg(2gf^{rbs}\bar{c}(z_2)G^{0b}(z_2)\nn\\
\\\nn&&-\delta^{rs}\mathcal{D}_{z_2}^i\frac{2\bar{c}^s(z_2)G_i^s(z_2)}{G^{0s}(z_2)}\bigg)\delta^3(z_1-z_2)\\\nn
\nn\\\nn13.)\left\{G^{0r}(z_1),\bar{c}^s(z_2)\right\}_{DB}=&&-\delta^{rs}\bigg(A_{z_1}^{-1}D_{z_1}E_{z_1}^{-1}\underline{C_{z_1}A_{z_1}^{-1}B_{z_1}E_{z_1}^{-1}\delta^3(z_1-z_2)}\\
\nn\\\nn&&+A_{z_1}^{-1}D_{z_1}E_{z_1}^{-1}\underline{C_{z_2}\delta^3(z_1-z_2)}A_{z_2}^{-1}B_{z_2}E_{z_2}^{-1}\\
\nn\\\nn&&+A_{z_1}^{-1}E_{z_2}^{-1}D_{z_2}A_{z_2}^{-1}B_{z_2}E_{z_2}^{-1}\underline{C_{z_2}\delta^3(z_1-z_2)}+\beta^{-1}_{z_1}C_{z_1}(\delta^3(z_1-z_2))E_{z_2}^{-1}\bigg),
\end{eqnarray*}
in these  brackets, the indices $i,j,k,l$ are space indices and,  $r,s$ are  free group indices even when they may appear repeatedly. The rest repeated indices are summed over their respective range. Since $C$ is operator valued of the form~$w^i \partial_i$, the underline indicates that $C$ acts on the underlined terms. 
              \section{conclusion}
                We have obtained and analysed the constraints along with formulating the Hamiltonian of the QCD  with the quadratic gauge  using  Dirac-Bergmann algorithm.  We found that there are three primary and one secondary constraint in the system, all of which are  second class. From this, we deduced that  $G^{ia}$ and $c^a$ are the only dynamical degrees of freedom in this gauge fixed theory. In the presence of constraints,  the canonical Hamiltonian obtained through Legendre's transform becomes anomalous.  We were required to  calculate the constraint matrix as in Eq.~\eqref{eq:Cmatrix}. We computed its inverse as in Eq.~\eqref{44m} using the Schur's complement method as order of operations matter in our case due to Grassmannian variables being involved. Since PBs do not remain compatible with second class constraints i.e., PBs among phase space variable may not hold on constraint surface, in order to be able to quantize the theory we generally take recourse to Dirac brackets defined in Eq.~\eqref{eq:DB} which are consistent with the second class constraints existing in the theory. They allow to us formulate the true Hamiltonian of the theory which is given at the end of Appendix III. 
                        
           \section{Appendix-I}
         In this Appendix, we explicitly calculate secondary constraint $\chi^a$ in Eq.~\eqref{eq:secondaryconstraint}. For this, we need fundamental equal time Canonical PBs of the theory which are given as follows,
         \begin{subequations}\label{1}
\begin{eqnarray}
	\{G^{ia}(x),\pi^{e}_j(y)\}&=&\delta^{ae}\delta^i_j\delta^3(x-y)=-\{\pi^{ia}(x),G^{e}_j(y)\},\\
	\{c^a(x),p_c^e(y)\}&=&-\delta^{ae}\delta^3(x-y)=\{p_c^a(x),c^e(y)\},\\
	\{\bar{c}^a(x),p_{\bar{c}}^e(y)\}&=&-\delta^{ae}\delta^3(x-y)=\{p_{\bar{c}}^a(x),\bar{c}^e(y)\},\\
	\{G_0^{a}(x),\pi^{0e}(y)\}&=&\delta^{ae}\delta^3(x-y)=-\{\pi^{0a}(x),G_0^e(y)\},   
\end{eqnarray}
         \end{subequations} the rest of PBs not mentioned are understood to be zero, while computing these brackets we use the metric $g^{{\nu}{\mu}}=\{-1,1,1,1\}$.
         Every bracket in this paper relies on these fundamental brackets. We shall use these brackets in later Appendices also. The primary Hamiltonian given as,
         \begin{equation*}
                   H_p=H_c+\int{d^3x}\bigg(v^e\pi_0^e+\bar{\omega}^ep_{\bar{c}}^e+
                  \omega^e\left(p_c^e-2\bar{c}
                  ^eG^{0e}\right)\bigg)
                  \end{equation*}                  
               where,$v^e$, $\bar{\omega}^e$, $\omega^e$ are the unknown Lagrange multipliers and are treated as constants. We now compute $\chi^a$
               as follows,                                                                                       
           \begin{eqnarray} \label{2}
         \nn\chi^{a}&=&\{\pi^{a}_0(x),H_p\}=\{\pi^{a}_0(x),H_c+\int{d^3y}\bigg((v^e\pi_0^e+\omega^e\left(p_c^e-2\bar{c}
           ^eG^{0e}\right)+\bar{\omega}^ep_{\bar{c}}^e)(y)\bigg)\}\approx0,\nn \\
       \noalign{ after expanding $H_c$ above, we write only those terms which has non vanishing PBs with $\pi^{0a}$ therefore }  \\          
            \chi^a&=&\int{d^3y}\Big(\{\pi^{a}_0(x),\frac{1}{2\zeta}\left(G_{\mu}^e(y)G^{e{\mu}}(y)\right)^2-G^{0e}(y)\left(\mathcal{D}_i\Pi_i(y)\right)^e\nn\\
             &+&2gf^{efg}\bar{c}^e(y)G_0^e(y)G_0^f(y)c^g(y)\}+\{\pi^{a}_0(x),\omega^e\left(p_c^e-2\bar{c}^e(y)G_0^e(y)\right)\}\Big)\approx 0           
               \end{eqnarray} 
                 Now, the simplifications of individual brackets (using fundamental PBs mentioned in Eq.\eqref{1}) are as follows,                
                 \begin{eqnarray*}
                 \int{d^3y}\{\pi^{a}_0(x),-G^{0e}(y)\left(\mathcal{D}_i\Pi^i(y)\right)^e\}&=&\mathcal{D}_i\pi^{ia}(x)\\
                 \\\int{d^3y}\{\pi^{a}_0(x),\frac{1}{2\zeta}\left(G_{\mu}^e(y)G^{e{\mu}}(y)\right)^2\}&=&-\frac{2}{\zeta}(G^{{\mu}a}(x)G_{\mu}^a(x))G^{a}_0(x)\\
                  \\\int{d^3y}\{\pi^{a}_0(x),2gf^{efg}\bar{c}^e(y)G_0^e(y)G_0^f(y)c^g(y)\}&=&-2g\bigg(f^{eag}\bar{c}^eG^{0e}(x)+f^{afg}\bar{c}^aG^{0f}(x)\bigg)c^g(x)\\
                  \\\int{d^3y}\{\pi^{a}_0(x),\omega^e\big(-2\bar{c}^e(y)G^{0e}(y)\big)\}&=&-2\bar{c}^a(x)\omega^a                                  
           \end{eqnarray*}               
          Substituting these simplification back in Eq. \eqref{2} we get the secondary constraint as,                         
             \begin{eqnarray*}
              \chi^a&&=\mathcal{D}_i\pi^{ia}(x)-\frac{2}{\zeta}(G^{{\mu a}}(x)G_{\mu}^a(x))G^{a}_0(x)-2g\bigg(f^{eag}\bar{c}^eG^{0e}(x)+f^{afg}\bar{c}^aG^{0f}(x)\bigg)c^g(x)-2\bar{c}^a(x)\omega^a\approx 0\\
              \noalign{ \ now we can put value $\omega^a$ from Eq.\eqref{eq:ome} in $\chi^a$ to get}\\
               \chi^a&&=\mathcal{D}_i\pi^{ia}(x)-\frac{2}{\zeta}(G^{{\mu}a}(x)G_{\mu}^a(x))G^{a}_0(x)+2gf^{afg}
               \bar{c}
               ^f(x)G^{0f}(x)c^g(x)+\frac{2\bar{c}^a(x)G_i^a(x)\mathcal{D}^ic^a(x)}{G^{0a}(x)}\approx0,           \end{eqnarray*}
         repeated indices other than $a$ are summed over.  This is secondary constraint obtained in Eq.\eqref{eq:secondaryconstraint}.
            \section{Appendix-II}                                                                         Now we calculate $\lambda^{ae}$mentioned in Eq.~\eqref{eq:ve} as,
                 \begin{eqnarray*}
                 \{\chi^a,\pi^e+\frac{p_{\bar{c}}^e\bar{c}^e}{G^{0e}}\}=&&\{\mathcal{D}_i\pi^{ia}(x)-\frac{2}{\zeta}(G^{{\mu}a}(x)G_{\mu}^a(x))G^{a}_0(x)+2gf^{abc}\bar{c}^b(x)G^{0b}(x)c^c(x) \\
                 \\&&+\frac{2\bar{c}^a(x)G_i^a(x)\mathcal{D}^ic^a(x)}{G^{0a}(x)},\pi_0^e(y)+\frac{p_{\bar{c}}^e(y)\bar{c}^e(y)}{G^{0e}(y)}\} =\lambda^{ae}
                 \\=&&-\{\frac{2}{\zeta}(G^{{\mu}a}(x)G_{\mu}^a(x))G^{a}_0(x),\pi_0^e(y)\}+\{2gf^{abc}\bar{c}^b(x)G^{0b}(x)c^c(x),\pi_0^e(y)\}\\
                 \\&&+\{\frac{2\bar{c}^a(x)G_i^a(x)\mathcal{D}^ic^a(x)}{G^{0a}(x)},\pi_0^e(y)\}+\{2gf^{abc}\bar{c}^b(x)G^{0b}(x)c^c(x),\frac{p_{\bar{c}}^e(y)\bar{c}^e(y)}{G^{0e}(y)}\}\\
                 \\&&+\{\frac{2\bar{c}^a(x)G_i^a(x)\mathcal{D}^ic^a(x)}{G^{0a}(x)},\frac{p_{\bar{c}}^e(y)\bar{c}^e(y)}{G^{0e}(y)}\}\\
                 \\=&&-\frac{2}{\zeta}\bigg(2G_0^e(x)G_0^a(x)-\delta^{ae}G^{{\mu}a}(x)G_{\mu}^a(x)\bigg)+2gf^{aec}\bar{c}^e(x)c^c(x)\\
                 \\&&-\frac{2\bar{c}^a(x)\delta^{ae}G_i^a(x)\mathcal{D}^ic^a(x)}{\big(G^{0a}(x)\big)^2}+2gf^{aec}c^c(x)\bar{c}^e(x)\\       
                 \\&&+\frac{2\delta^{ae}G_i^a(x)\mathcal{D}^ic^a(x)\bar{c}^a}{\big(G^{0a}(x)\big)^2}\\                 
                 \\=&&-\frac{2}{\zeta}\bigg(2G_0^e(x)G_0^a(x)-\delta^{ae}G^{{\mu}a}(x)G_{\mu}^a(x)\bigg)-\frac{4\bar{c}^a(x)\delta^{ae}G_i^a(x)\mathcal{D}^ic^a(x)}{\big(G^{0a}(x)\big)^2}.                 
                 \end{eqnarray*}                                  
                 Now different PBs  appearing in $\mathcal{F}^a(G_{\mu}^a,c^a,\bar{c}^a)$ are as given below,                 
              \begin{eqnarray*}            
                \nn1.)&&\int{d^3y}\left\{\mathcal{D}_i\pi^{ia}(x),\frac{1}{4}F_{jk}^eF^{ejk}(y)\right\}
               =-\mathcal{D}_i\bigg(\mathcal{D}_jF^{aij}(x)\bigg)
               \\\nn2.)&&\int{d^3y}\left\{\mathcal{D}_i\pi^{ia}(x),\frac{1}{2\zeta}(G_{\mu}^e(y)G^{{\mu}e}(y))^2\right\}
              =-\frac{2}{\zeta}\mathcal{D}_i\bigg(G_{\nu}^a(x)G^{a{\nu}}(x)G^{ia}(x)\bigg)\\\nn              
               \nn\\\nn3.)&&\int{d^3y}\left\{\mathcal{D}_i\pi^{ia}(x),-\bigg(\frac{G_j^e(y)(\mathcal{D}^{j}c^e(y))}{G^{0e}(y)}+gf^{efg}G^{0f}
                (y)c^g(y)\bigg)p_c^e\right\}\\\nn
                \\\nn&&=\mathcal{D}_i\bigg(\frac{(\mathcal{D}^ic^a(x))p_c^a(x)}{G^{0a}(x)}\bigg)-g\bigg(\mathcal{D}
                _i\frac{f^{aeg}c^gG_i^ep_c^e}{G^{0e}}\bigg)\\ \nn
         \\\nn4.)&&\int{d^3y}\left\{-\frac{2}{\zeta}\left(G^{a\mu}(x)G^a_{\mu}(x)\right)G^{0a}(x),\frac{1}{2}\pi^{je}(y)\pi_j^e(y)\right\}
        =-\frac{4}{\zeta}G^{ai}(x)\pi_i^a(x)G^{0a}(x)\\\nn      
            \nn\\\nn5.)&&\int{d^3y}\left\{-\frac{2}{\zeta}\left(G^{a\mu}(x)G^a_{\mu}(x)\right)G^{0a}(x),-G^{0e}(y)\left(\mathcal{D}
            _j\pi^{je}(y)\right)\right\}
       =-\frac{4}{\zeta}G^{ai}(x)G^{0a}(x)\mathcal{D}_iG^{0a}(x)\nn           
          \nn\\\nn6.)&&\int{d^3y}\left\{2gf^{abc}\bar{c}^b(x)A^{0b}(x)c^c(x),\frac{p^e_{\bar{c}}(y)}{G^{0e}(y)}\bigg(\mathcal{D}
          _i\left(\bar{c}^e(y)G^{je}(y)\right)-gf^{efg}G^{0f}(y)G^{0g}(y)\bar{c}^f(y)\bigg)\right\}\\\nn
         \\\nn&&=2gf^{abc}c^c\bigg(\mathcal{D}_i\big(\bar{c}^b(x)G^{ib}(x)\big)-gf^{bfg}G^{0f}(x)G^{0g}(x)\bar{c}^f(x)\bigg)\\\nn
         \\\nn7.)&&\int{d^3y}\left\{2gf^{abc}\bar{c}^b(x)A^{0b}(x)c^c(x),-\bigg(\frac{G^e_j(y)\mathcal{D}^jc^e(y)}{G^{0e}(y)}+gf^{efg}
         G^{of}(x)c^g(x)\bigg)p_c^e(y)\right\}\\\nn
         \\\nn&&=-2gf^{abc}\bar{c}^b(x)G^{0b}(x)\bigg(\frac{G_i^e(x)\mathcal{D}^ic^c(x)}{G^{0c}(x)}+gf^{cfg}G^{0f}(x)c^g(x)
         \bigg)\\\nn
         \\\nn8.)&&\int{d^3y}\left\{\frac{2\bar{c}^a(x)G_i^a(x)\mathcal{D}_ic^a(x)}{G^{0a}(x)},\frac{p_{\bar{c}}^e(y)}{G^{0e}(y)}
         \bigg(\mathcal{D}_j\left(\bar{c}^e(y)G^{je}(y)\right)-gf^{efg}G^{0f}(y)G^{0g}(y)\bar{c}^f(y)\bigg)\right\}\\\nn
         \\\nn&&=2\frac{G_i^a(x)\mathcal{D}^ic^a(x)}{\left(G^{0a}(x)\right)^2}\bigg(\mathcal{D}_j\left(\bar{c}^a(x)G^{ja}(x)
         \right)-gf^{abc}G^{0f}(x)G^{0g}(x)\bar{c}^f(x)\bigg)\\\nn
         \\\nn9.)&&\int{d^3y}\left\{\frac{2\bar{c}^a(x)G_i^a(x)\mathcal{D}_ic^a(x)}{G^{0a}(x)},-\bigg(\frac{G^e_j(y)\mathcal{D}^jc^e(y)}
         {G^{0e}(y)}+gf^{efg}G^{of}(y)c^g(y)\bigg)p_c^e(y)\right\}\\\nn
         \\&&=-\frac{2\bar{c}^a(x)G_i^a(x)}{G^{0a}(x)}\mathcal{D}^i\bigg(\left(\frac{G_j^a(x)\mathcal{D}^jc^a(x)}{G^{0a}
         (x)}\right)+gf^{afg}G^{0f}(x)c^g(x)\bigg),
         \end{eqnarray*} 
     index $a$ is treated as free index.
   
         The  Poission Brackets with covariant derivative have been calculated using the general procedure shown below. 
          \begin{eqnarray}          
          \int{d^3y}\{\mathcal{X}^{ia}(x)\mathcal{D}_ic^a(x),\mathcal{Y}^{e}(y)p_c^e(y)\}
           &=&
            -\int{d^3y}\mathcal{X}^{ia}(x)\mathcal{Y}^{e}(y)\{\mathcal{D}_ic^a(x),p_c^e(y)\},\ \\ \noalign{since $ \mathcal{X}^{ia}(x),\mathcal{Y}^e(y)$  are field dependent grassmann functions and have trivial PB with every other term in the PB. Group index $a$ is free as the left term of PB comes from $\chi^a$ and $e$ summed over as the right term of PB comes from $H_p$, therefore}\nn\\
          &=&-\int{d^3y}\bigg(\mathcal{X}^{ia}(x)\mathcal{Y}^{e}(y)\{\partial^x_{i}c^a(x)-gf^{abc}G_i^b(x)c^c(x),p_c^e(y)\}\bigg)\nn\\
          &=&-\int{d^3y}\bigg(\mathcal{X}^{ia}(x)\mathcal{Y}^{e}(y)\partial^x_{i}(-\delta^{ae}\delta^3(x-y))\nn\\
          &-&gf^{abc}G_i^b(x)(-\delta^{ce}\delta^3(x-y))\bigg)\nn\\                                                  
          &=&\int{d^3y}\mathcal{X}^{ia}(x)\partial_i^y\mathcal{Y}^a(y)\delta^{ae}\delta^3(x-y)\nn\\                                        
          &-&\int{d^3y}gf^{abc}G_i^b(x)(\delta^3(x-y))\left(\mathcal{X}^{ia}(x)\mathcal{Y}^{c}(y)\right)\label{Gausslaw},\\
         \noalign{we have used the property $ \partial_i^x \delta^3(x-y)=- \partial_i^y \delta^3(x-y)$ and then Gauss divergence theorem considering that fields vanish at infinity in arriving at the first term in the above Eq.~\eqref{Gausslaw}, therefore }\nn\\
          &=&\mathcal{X}^{ia}(x)\mathcal{D}_i^x\mathcal{Y}^a(x).
         \end{eqnarray}
         similarly,
          \begin{eqnarray*} 
           \int{d^3y}\{\mathcal{V}^{ia}(x)\mathcal{D}_i\pi^{ia}(x),\mathcal{W}^{e}(y)G^{e}_j(y)\}&=&-\mathcal{V}^{ia}(x)\mathcal{D}_i^x\mathcal{W}^a(x).
           \end{eqnarray*}
         \section{Appendix-III}
         Here we calculate some non trivial Dirac Brackets as  given below,                                          
\begin{eqnarray*}                                                                        
              1.)&&\left\{G^{0r}(z_1),G^{0s}(z_2)\right\}_{DB}\\              
             &&=\left\{G^{0r}(z_1),G^{0s}(z_2)\right\}-\int{d^3x}\int{d^3y}\sum_a\sum_{LM}\left\{G^{0r}(z_1),\phi_L\right\}(\mathcal{M}^{-1})^{LM}\left\{\phi_M,G^{0s}(z_2)\right\}\\
             \\&&=-\int{d^3x}\int{d^3y} \ \sum_a\left\{G^{0r}(z_1),\pi^{0a}(x)\right\}\big(-\beta^{-1}\tau\Omega^{-1}\big)\left\{\pi^{0a}(y),G^{0s}(z_2)\right\}\\              
              \\&&=\int{d^3x}\int{d^3y} \ \delta^{rs}(\delta^3(x-z_1))\big(A_x^{-1}+(A_x^{-1})^2D_xE_x^{-1}B_x\big)\big(D_{x}E_{x}^{-1}C_{y} +C_{x}E_{y}^{-1}D_{y}\big)\\
              \\&&\times \big(A_y^{-1}-\big(A_y^{-1})^2B_yE_y^{-1}D_y\big)\delta^3(x-y)\delta^3(y-z_2)\\
              \\&&=\int{d^3x}\int{d^3y} \ \delta^{rs}\big(\delta^3(x-z_1)\big)\big(A_x^{-1}D_xE_x^{-1}C_yA_y^{-1}+A_x^{-1}C_xE_y^{-1}D_yA_y^{-1}\big)\delta^3(x-y)\delta^3(y-z_2)\\
               \\&&=\int{d^3x}\int{d^3y} \ \delta^{rs}\big(\delta^3(x-z_1)\big)\bigg(\big(A_x^{-1}D_xE_x^{-1}C_yA_y^{-1}\big)\delta^3(x-y)\delta^3(y-z_2)\\
               \\&&+\big(A_x^{-1}C_xE_y^{-1}D_yA_y^{-1}\big)\delta^3(x-y)\delta^3(y-z_2)\bigg)\\
               \\&&=\int{d^3x}\int{d^3y} \ \delta^{rs}\big(\delta^3(x-z_1)\big)\bigg(A_x^{-1}D_xE_x^{-1}\bigg(\underline{C_yA_y^{-1}}\delta^3(x-y)\delta^3(y-z_2)\\
               \\&&+\underline{C_y\delta^3(x-y)}\delta^3(y-z_2)A_y^{-1}+\underline{C_y\delta^3(y-z_2)}A_y^{-1}\delta^3(x-y)\bigg)\bigg)\\\
               \\&&+\bigg(A_x^{-1}\underline{C_x\big(\delta^3(x-y)\big)}\delta^3(y-z_2)E_y^{-1}D_yA_y^{-1}\bigg)\\                             
               \\&&=\delta^{rs}\bigg(\left(A_{z_1}^{-1}D_{z_1}E_{z_1}^{-1}\right)\left(\underline{C_{z_1}A_{z_1}^{-1}\delta^3(z_1-z_2)}+\underline{C_{z_2}\delta^3(z_1-z_2)}A_{z_2}^{-1}\right)+A_{z_1}^{-1}\underline{C_{z_1}\delta^3(z_1-z_2)}A_{z_2}^{-1}D_{z_2}E_{z_2}^{-1}\bigg) \\   
                \end{eqnarray*}
               \begin{eqnarray*}                                         
            2.)&&\left\{G^{kr}(z_1),\bar{c}^s(z_2)\right\}_{DB}\\
                \\&&=\left\{G^{kr}(z_1),\bar{c}^s(z_2)\right\}-\int{d^3x}\int{d^3y}\sum_a\sum_{LM}\left\{G^{kr}(z_1),\phi_L^a(x)\right\}(\mathcal{M}^{-1})^{LM}\left\{\phi_M^a(y),\bar{c}^s(z_2)\right\}\\
                \\&&=-\int{d^3x}\int{d^3y}\sum_a\left\{G^{kr}(z_1),\phi_2\right\}(\mathcal{M}^{-1})^{24}\left\{\phi_4,\bar{c}^s(z_2)\right\}\\
                \\&&=-\int{d^3x}\int{d^3y}\sum_a\left\{G^{kr}(z_1),\mathcal{D}_i\pi^{ia}(x)\right\}(\mathcal{M}^{-1})^{24}\left\{p_{\bar{c}}^a(y),\bar{c}^s(z_2)\right\}\\
                \\&&=-\int{d^3x}\int{d^3y}\sum_a \mathcal{D}^{k}_{z_1}\left(\delta^{ra}\delta^3(x-z_1)\right)(-A_y^{-1}B_yE_y^{-1}\delta^3(x-y))\left(-\delta^{as}\delta^3(y-z_2)\right)\\
                \\&&=-\mathcal{D}^{k}_{z_2}\left(\delta^{rs}\delta^3(z_2-z_1)\right)\left(A_{z_2}^{-1}B_{z_2}E_{z_2}^{-1}\right)                                    
                  \end{eqnarray*}
To further establish credibility and consistency of the results obtained, we present  two particular instances where the Dirac bracket of a dynamical quantity with second class constraint goes to  zero  non trivially.    

\begin{eqnarray*}
1.)&&\left\{G^{0r}(z_1),p_{\bar{c}}^s(z_2)\right\}_{DB}\\              
                 \\&&=\{G^{0r}(z_1),p_{\bar{c}}^s(z_2)\}-\int{d^3x}\int{d^3y}\sum_a\sum_{LM}\{G^{0r}(z_1),\phi_L\}(\mathcal{M}^{-1})^{LM}
                 \{\phi_M,p_{\bar{c}}^s(z_2)\}\\         
                 \\&&=-\int{d^3x}\int{d^3y}\sum_a\bigg(\{G^{0r}(z_1),\phi_1\}(\mathcal{M}^{-1})^{12}\{\phi_2,p_{\bar{c}}^s(z_2)\}\\
                 \\&&+\{G^{0r}(z_1),\phi_1\}(\mathcal{M}^{-1})^{13}\{\phi_3,p_{\bar{c}}^s(z_2)\}\bigg)\\
                 \\&&=-\int{d^3x}\int{d^3y}\sum_a\bigg(\delta^{ra}\delta^3(x-z_1)\big(-A_x^{-1}(1+A_x^{-1}D_xE_x^{-1}B_x)\big)(-\delta^{as}
                 D_y\delta^3(y-z_2))\\
                 \\&&+\big(\delta^{rs}\delta^3(x-z_1)\big)\big(A_x^{-1}D_xE_x^{-1}\big)\big(-\delta^{as}E_y\delta^3(y-z_2)\big)\bigg)\\
                 \\&&=A_{z_1}^{-1}D_{z_1}-A_{z_1}^{-1}D_{z_1}\\                 
                &&=0\\  
                \\2.)&&\left\{\pi^{r}_0(z_1),\bar{c}^s(z_2)\right\}_{DB}\\
                \\&&=\left\{\pi^{r}_0(z_1),\bar{c}^s(z_2)\right\}-\int{d^3x}\int{d^3y}\sum_a\sum_{LM}\left\{\pi^{r}_0(z_1),\phi_L\right\}(\mathcal{M}^{-1})^{LM}\left\{\phi_M,\bar{c}^s(z_2)\right\}\\
                 \\&&=-\int{d^3x}\int{d^3y}\sum_a\bigg(\{\pi^{r}_0(z_1),\phi_2\}(\mathcal{M}^{-1})^{24}\{\phi_4\,\bar{c}^s(z_2)\}+\{\pi^{r}_0(z_1),\phi_3\}(\mathcal{M}^{-1})^{34}\{\phi_4\,\bar{c}^s(z_2)\} \bigg)\\
                 \\&&=-\int{d^3x}\int{d^3y}\sum_a\bigg(A_x\delta^{ra}\delta^3(x-z_1)\big(-A_y^{-1}B_yE_y^{-1}\delta^3(x-y)\big)\big(-\delta^{as}\delta^3(y-z_2)\big)\\
                 \\&&+B_x\delta^{ra}\delta^3(x-z_1)\big(E_y^{-1}-(E_y^{-1})^2D_yA_y^{-1}B_y\delta^3(x-y)\big)\big(-\delta^{as}\delta^3(y-z_2)\big)\bigg)\\
                 &&=-B_{z_1}E_{z_1}^{-1}+B_{z_1}E_{z_1}^{-1}\\
                 &&=0
                 \end{eqnarray*}  
 
 In rest of the case, DB of secondary constraint trivially vanish.                                                           
 \subsection{Hamiltonian}
With the Dirac brackets in hand, we can move on to formulating the primary Hamiltonian of the theory by putting secondary constraints exactly equal to zero in the Primary Hamiltonian.
Making all the required substitutions the primary Hamiltonian is obtained as follows,             
             \begin{eqnarray}
              \nn H_{p}=&&\int{d^3x}\bigg(\frac{1}{2}\Pi^{ia}\Pi_i^a+\frac{1}{4}F_{ij}^aF^{aij}+\frac{1}{2\zeta}
              \nn \left(G_{\mu}^aG^{a{\mu}}\right)^2-G^{0a}\left(\mathcal{D}_i\Pi_i\right)^a\\\nn
              \\&&+2gf^{abc}\bar{c}^aG_0^aG_0^bc^c+2\bar{c}^aG^{ai}\left(\mathcal{D}_ic\right)^a\bigg)
              \end{eqnarray}
              Quantization of the theory from here onwards would be straight forward task.                                                                                                 
                                                                                                    
\bibliographystyle {unsrt}        
\bibliography{Ref2026}                                                                                                                                                                              
\end{document}